\documentclass[prl,twocolumn,groupedaddress,floatfix]{revtex4}
\usepackage{graphicx}
\usepackage{amsmath}
\usepackage{amssymb}
\usepackage{bm}
\usepackage{color}
\usepackage{hyperref}
\usepackage{tabularx}
\usepackage{multirow}
\usepackage{braket}
\usepackage{epstopdf}
\usepackage{physics}
\usepackage{comment}

\usepackage{stackengine}

\newcolumntype{C}[1]{>{\centering\arraybackslash}m{#1}}

\newcommand{\be}{\begin{equation}}
\newcommand{\ee}{\end{equation}}

\newcommand{\bea}{\begin{eqnarray}}
\newcommand{\eea}{\end{eqnarray}}

\begin{document}
\title{Optimal Josephson diode effect due to thermal fluctuations}

\author{Ziyang Ding}
\author{Noah F. Q. Yuan}
\email{yuanfanqi@sjtu.edu.cn}
\affiliation{Tsung-Dao Lee Institute, Shanghai Jiao Tong University, Shanghai 201210, China}
\affiliation{School of Physics and Astronomy, Shanghai Jiao Tong University, Shanghai 200240, China}

\begin{abstract}
We theoretically study the temperature dependence of the Josephson diode effect. Our analysis reveals a material-independent non-monotonic behavior due to thermal fluctuations alone: the diode efficiency is enhanced at lower temperatures but suppressed at higher temperatures, with an optimal efficiency occurring at an intermediate temperature. We analyze the underlying mechanisms, perform model calculations, and propose experimental candidates such as iron-based superconductors and asymmetric superconducting quantum interference devices (SQUIDs).
\end{abstract}                          	
\maketitle
\textit{\textcolor{blue}{Introduction}}---
The supercurrent diode effect (SDE) is a class of nonreciprocal phenomena \cite{ando2020} where the critical current magnitude depends on the supercurrent direction in superconducting devices, which fundamentally requires the breaking of key symmetries, most notably time-reversal and inversion symmetry, and has been studied in single superconductors \cite{yuan, ikeda, ilic, he0,he} and heterostructures \cite{pal, noneq, souto, general theory,JHu}.

In Josephson junctions (JJs), the SDE manifests as the Josephson diode effect (JDE) \cite{chen2018}. 
A well-established mechanism for the JDE involves high-order harmonics in the current-phase relation (CPR) \cite{pal,noneq, souto,general theory,JHu}. However, the JDE behavior across different temperature regimes, particularly the generic temperature dependence of diode efficiency, remains an open question that has prompted recent numerical \cite{congjunwu,seleznev} and experimental studies \cite{KLWang,reinhardt,dongP,daido2022}.

In this work, we explore the temperature dependence of JDE and identify three distinct temperature regimes \cite{daido2023}: the quantum regime at low temperatures, where quantum fluctuations dominate; the Josephson regime at intermediate temperatures, where the order parameters' magnitudes are stable but phases are susceptible to thermal noise; and the Ginzburg-Landau (GL) regime near the critical temperature, where the order parameters are suppressed by strong thermal fluctuations.

Our central finding is that the diode efficiency exhibits a pronounced \textit{non-monotonic} temperature dependence, which we analyze in three regimes.
In the Josephson regime, we employ the resistively and capacitively shunted junction (RCSJ) model with stochastic noise \cite{stewart,franz,steiner,martinis,fulton,ivanchenko, ingold2}, and perform detailed calculations to demonstrate that at low temperatures, asymmetric stochastic processes activated at low temperatures enhance the JDE, while generic stochastic processes proliferating at higher temperatures weaken it.
In the GL regime, a mean-field analysis~\cite{pal,26,27,28,29} demonstrates that the diode efficiency vanishes linearly as the critical temperature is approached.
Finally, in the quantum regime, we quantize the JJ and estimate the temperature threshold below which quantum fluctuations become significant.

Our results are consistent with the recent experimental observation \cite{KLWang, dongP}, and may apply to a wide range of superconducting devices, such as JJs made of asymmetric SQUIDs \cite{souto,seleznev, yerin, huangZ}, 
graphene layers \cite{grapheneSC,GJJ}, or twisted transition metal dichalcogenides \cite{guerci,TMDSC}.

\begin{figure}
\includegraphics[width=\columnwidth]{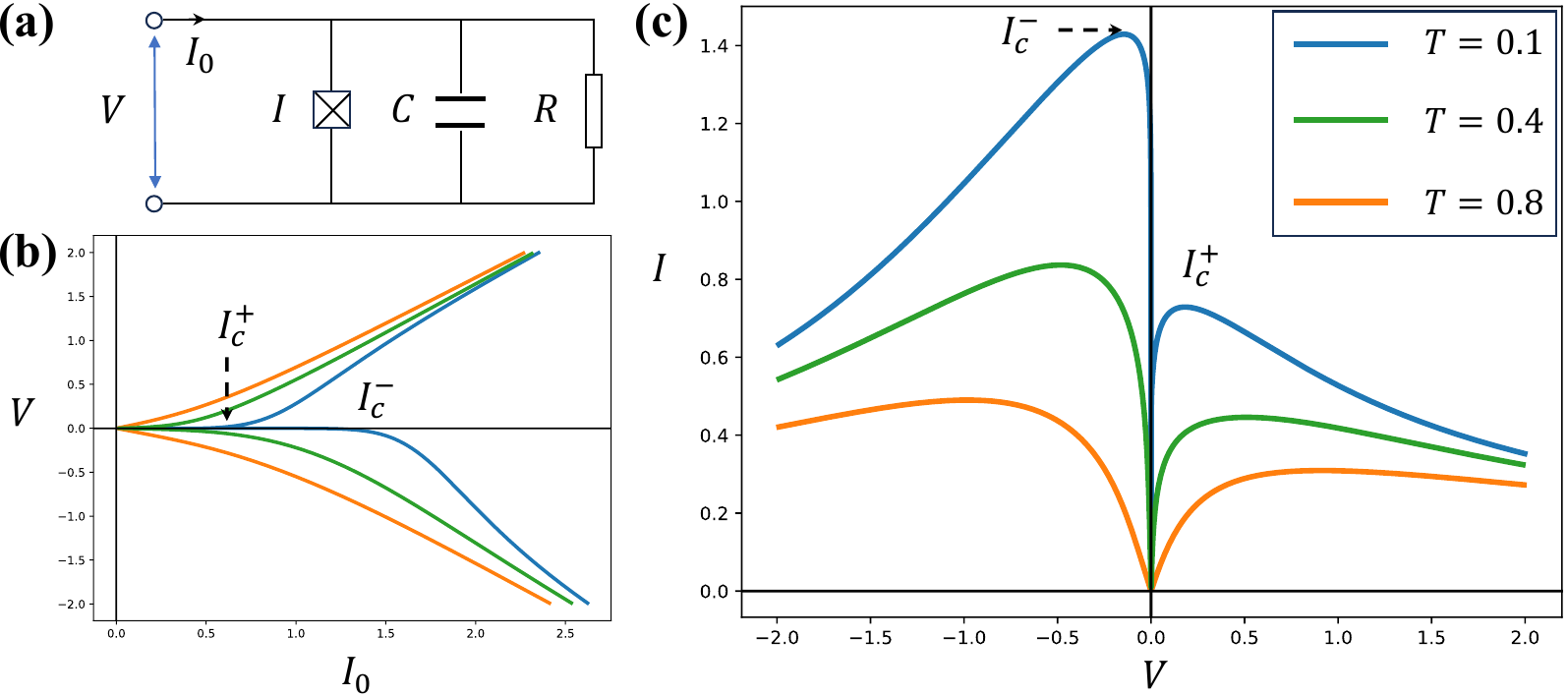}
\caption{
(a) Schematic of the RCSJ model. 
(b) $V$-$I_0$ relation and 
(c) $I$-$V$ relation
at different temperatures $T$ with critical currents $I_c^{\pm}$ highlighted.
In (b, c) the minimal model is used with $J_{1,2}=1$ and $\theta=\pi/2$. We set $\mu=k_B=1$ for simplicity. 
}\label{fig1}
\end{figure}

We first examine the Josephson regime using the RCSJ model, then analyze the GL regime using mean-field theory, and finally estimate the crossover temperature to the quantum regime.

\textit{\textcolor{blue}{Model and symmetry analysis}}---
In this work, we focus on small JJs and spatial variations are neglected.
The total current $I_0$ injected into the JJ, as illustrated in Fig. \ref{fig1}(a), consists of three components: the Josephson supercurrent $I(\phi)=\frac{2e}{\hbar}U'(\phi)$ with JJ potential $U(\phi)$ and phase difference $\phi$, a displacement current through the capacitance $C$, and an ohmic quasiparticle current through the resistance $R$. This leads to the resistively and capacitively shunted junction (RCSJ) model
\begin{equation}\label{eq_EE}
RC\ddot{\phi} + \dot{\phi} = -\mu F'(\phi) + \xi(t),
\end{equation}
where $\mu = (2e/\hbar)^2 R$ is the mobility. The free energy $F(\phi)$, including the effect of an external current $I_0$, is
\begin{equation*}\nonumber
F(\phi) = U(\phi) - ({\hbar}/{2e}) I_0\phi,
\end{equation*}
and the white noise $\xi(t)$ is from the environment
\begin{equation*}\nonumber
\langle \xi(t) \rangle = 0, \quad \langle \xi(t)\xi(t') \rangle = 2\mu k_B T\delta(t-t').
\end{equation*}

In general, we need to break the following generalized time-reversal symmetry to realize JDE 
\be\label{eq_sym}
\mathcal{T}_{\Phi}:
I(\Phi+\phi)\to -I(\Phi-\phi).
\ee
The time-reversal and inversion symmetries correspond to $\Phi=0$. We require $\mathcal{T}_{\Phi}$ ($\forall\Phi$) to be broken to realize JDE.

To describe this non-sinusoidality and asymmetry, we employ a minimal model 
\begin{equation}\label{eq_UPR}
U(\phi)=-J_1\cos\phi-\frac{1}{2}J_2\cos(2\phi+\theta),
\end{equation}
where $J_{1}, J_2>0$ represent Josephson coupling energies for single and double Cooper pair tunneling processes, respectively, and $\theta \in [0,2\pi)$ is the phase shift between two tunneling processes. The corresponding CPR is
\begin{equation*}\nonumber
I(\phi)=\frac{2e}{\hbar}U'(\phi)=I_1\sin\phi+I_2\sin(2\phi+\theta),
\end{equation*}
with $I_n = 2eJ_n/\hbar$ $(n=1,2)$. The presence of the higher harmonic $I_2$ generates a non-sinusoidal CPR, and $\theta$ produces the asymmetry crucial for nonreciprocity, as elaborated soon. 
This form of potential is also consistent with the Ginzburg-Landau theory, as will be discussed in the section of Ginzburg-Landau analysis.

To characterize the junction's transport properties, we numerically solve Eq. (\ref{eq_EE}) for the phase $\phi(t)$ and hence $I(t),V(t)$ under stochastic noise, and then compute the steady current $I$ and steady voltage $V$, which are averages of $I(t)$ and $V(t)$ over noise and long time, 
yielding the $V$-$I_0$ and 
$I$-$V$ relations in Fig. \ref{fig1} (b) and (c) respectively.
The steady current $I$ has two critical magnitudes $I_c^{\pm}$ along two opposite directions.

At \(T=0\), a reflection symmetry
\(U(\Phi+\phi)=U(\Phi-\phi)\)
guarantees reciprocal critical currents,
where time-reversal and inversion symmetries correspond to $\Phi=0$, and
mirror symmetry or emergent symmetry may also serve as the $\mathbb{Z}_2$ symmetry.
At $T>0$, we find that $I_c^{+}=I_{c}^{-}$ for any $\mathbb{Z}_2$-symmetric potential, namely our symmetry analysis still applies under thermal effects and the white noise $\xi(t)$ does not introduce additional symmetry breaking.

A microscopic $\mathbb{Z}_2$-asymmetric potential can be more intricate than the minimal model. For instance, the potential $U=U_{+}+U_{-}$ of a SQUID is from the interference of two arms: $U_{\pm}(\phi)=-\Delta_{\pm}\sqrt{1-D_{\pm}\sin^2[(\phi\pm\chi)/2]}$, where $\chi=\pi\Phi/\Phi_0$ with the magnetic flux $\Phi$ and the flux quantum $\Phi_0=h/2e$. The parameters $\Delta_{\pm}$ and $D_{\pm}$ denote the pairing gap and barrier transparency for each arm. A combination of finite flux away from symmetry-restoring values (\(\chi\notin \frac{\pi}{2}\mathbb{Z}\)) and asymmetry between the two arms (\(\Delta_{+}\neq\Delta_{-}\), \(D_{+}\neq D_{-}\)) can break the relevant \(\mathbb{Z}_2\) reflection symmetries and produce the JDE. Nevertheless, we use the minimal model in the rest of this work to demonstrate the essential underlying physics.

A three-terminal Josephson device provides an interesting circuit-level realization of the minimal model. As shown by Gupta \cite{Gupta2023}, a triangular network of three conventional Josephson junctions with a floating terminal generates an effective higher-harmonic current-phase relation. In the symmetric limit, it corresponds to \(J_2/J_1=1\), with \(\theta=-\phi_e\) tunable by the magnetic flux through the central loop. This provides access to the parameter regime \(J_2/J_1\sim1\) and \(\theta\) near, but away from, \(k\pi\), where our model predicts the strongest thermal enhancement.

The diode efficiency, quantifying the current nonreciprocity, is defined in terms of critical currents $I_{c}^{\pm}$ as
\begin{equation}\label{eq_eta}
\eta \equiv \frac{I_c^{+} - I_c^{-}}{I_c^{+} + I_c^{-}}.
\end{equation}
Breaking all $\mathbb{Z}_2$ symmetries implies $\sin\theta\neq 0$ in the minimal model. The relation \(\eta(-\theta)=-\eta(\theta)\), together
with \(2\pi\)-periodicity, implies that the Fourier expansion contains only sine terms:
\[
\eta(\theta)=\sum_{n=1}^{\infty}\tilde{\eta}_n\sin(n\theta),
\]
where \(\tilde{\eta}_n\) depends on the dimensionless Josephson couplings \(J_{1,2}/k_BT\).

\begin{figure}
\includegraphics[width=\columnwidth]{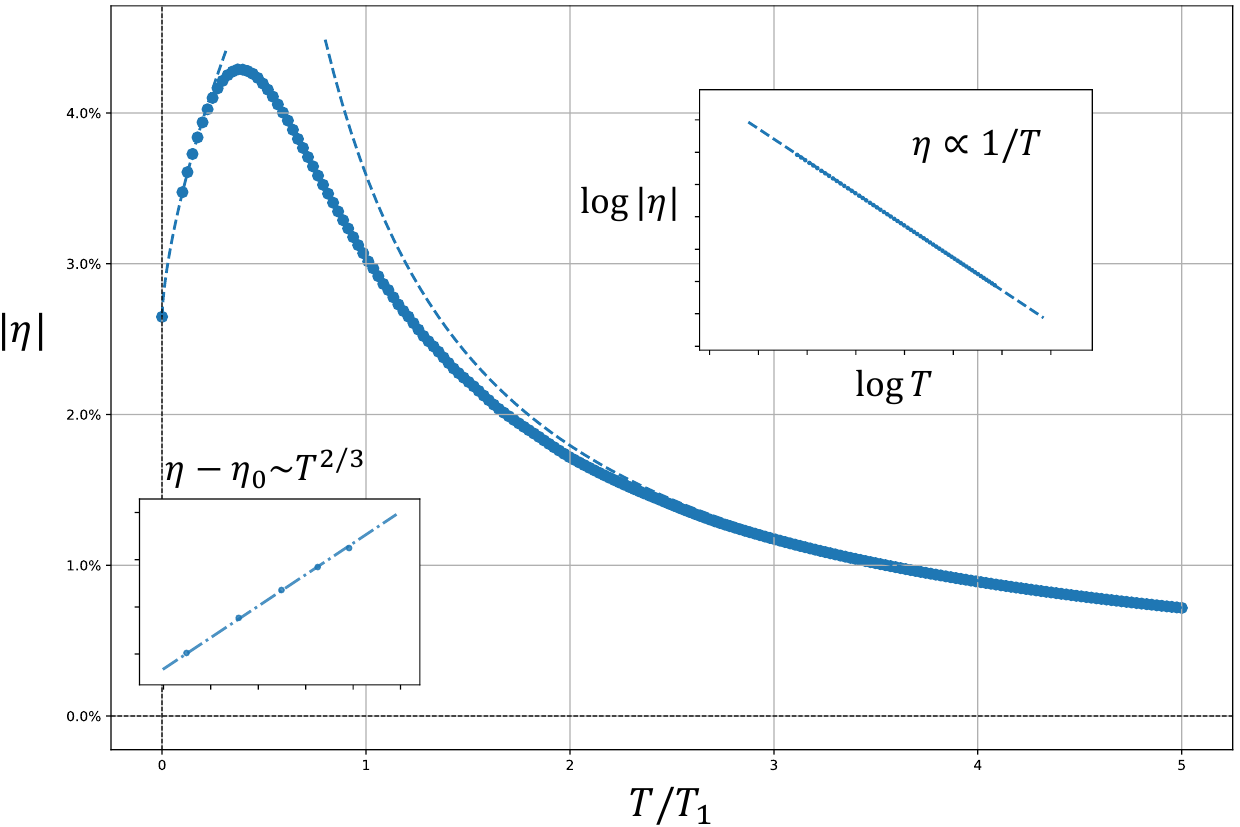}
\caption{Temperature dependence of the diode efficiency $\eta(T)$, which is optimal $\eta=\eta_m$ at $T=T_m$ and $\eta=\eta_0$ at $T=0$. Insets: Log-log plots showing the $T^{2/3}$ scaling at low-$T$ and the $1/T$ scaling at high-$T$. Here $J_1=J_2$ and $\theta=1.05\pi$ in the minimal model $U(\phi)$, and we define $T_1\equiv J_1/k_B$.
}\label{fig2}
\end{figure}

As $T$ increases, both $I_{c}^{\pm}$ decrease due to thermal effect, as shown in Fig. \ref{fig1}(b, c). However, the dimensionless $\eta$ will undergo a non-monotonic change as plotted in Fig. \ref{fig2}.
At $T=0$, the diode efficiency $\eta\equiv\eta_0$ depends on $J_2/J_1$ and $\theta$ \cite{pal,noneq, souto,general theory}.
At low temperatures, thermal effects that reflect the potential asymmetry lead to an initial enhancement of JDE.
In the high-temperature limit, thermal effects that wash out the potential details suppress the diode effect.
The detailed behavior of $\eta(T)$ is emphasized by the dashed guidelines and log-log insets of Fig. \ref{fig2}, as will be elaborated in the next section.

In the following section, we elaborate our calculations of $\eta(T)$, by analyzing the stochastic phase dynamics (i.e. \textit{phase diffusion}) in the RCSJ model, and elaborating the competition between two types of phase diffusion processes, phase slips versus phase wandering.

\textit{\textcolor{blue}{Phase slips versus phase wandering}}---
At finite temperatures, environmental thermal noise disrupts phase coherence, leading to stochastic phase dynamics. 
These stochastic processes are naturally described by the probability density $p(\phi,t)$ for the phase difference in the interval $(\phi,\phi+d\phi)$ at time $t$, whose evolution is governed by the Fokker-Planck equation (FPE) \cite{ivanchenko,steiner,VA,DE,RMP}
\be\label{eq_FPE}
\partial_t p=\mu\partial_{\phi}\{ k_BT\partial_{\phi}p+ F'(\phi)p\}.
\ee
As shown in the Supplementary Materials (SM), the deterministic FPE framework is equivalent to the stochastic RCSJ model.
By solving the FPE, we obtain the steady-state distribution $p(\phi)$ at $t\to\infty$ and then work out the steady current and the steady voltage. 

\begin{figure}
\includegraphics[width=\columnwidth]{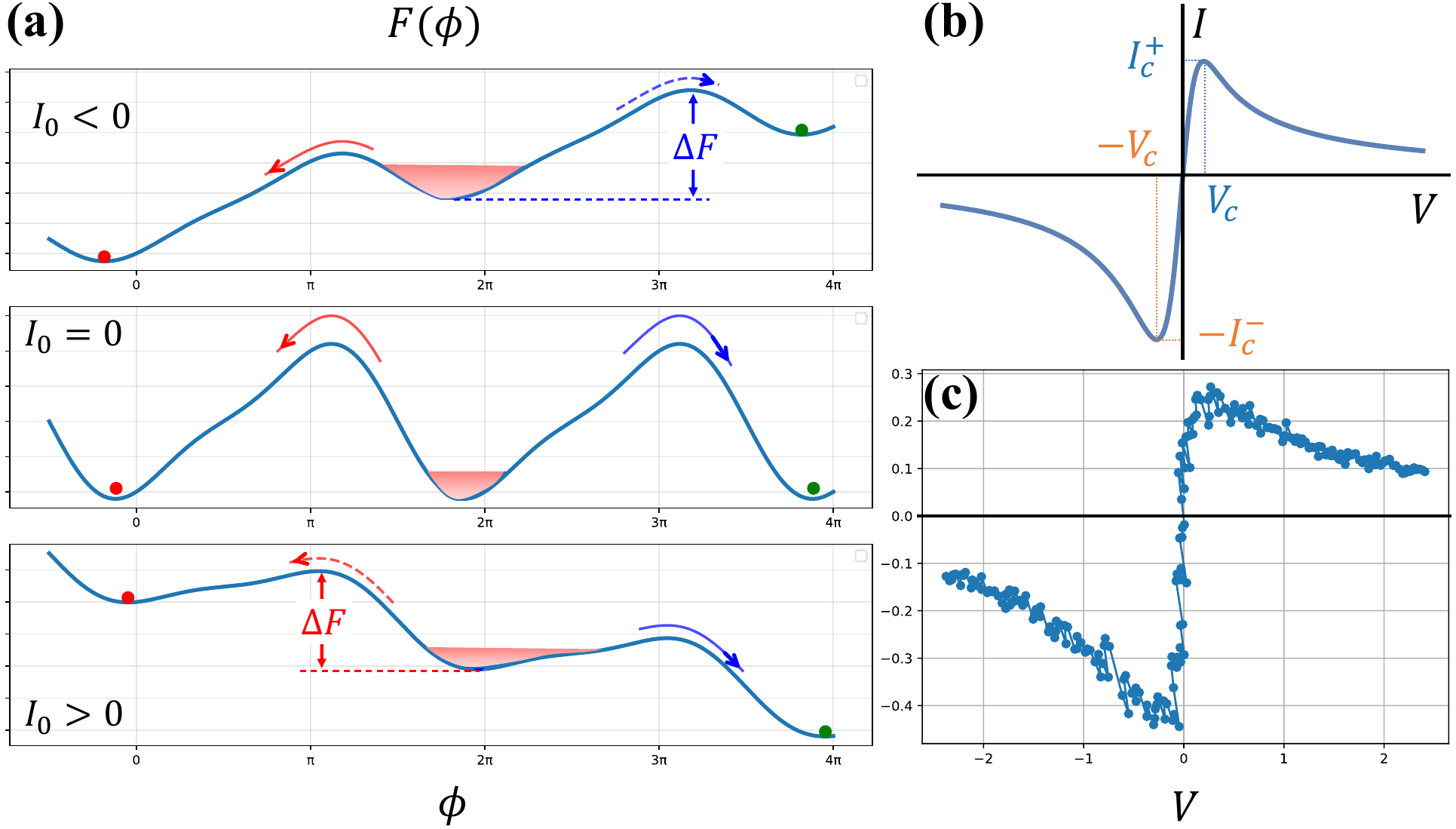}
\caption{(a) The phase slips depicted in the washboard model $F(\phi)$. The $I$-$V$ relations are derived from (b) the analytical expression Eq. (\ref{eq_IV}) and (c) the numerical solution to RCSJ model Eq. (\ref{eq_EE}) with $\mu k_BT=0.8$, $J_{1,2}=1$ and $\theta=\pi/2$. We set $\mu=k_B=1$ for simplicity.
}\label{fig3}
\end{figure}

A pivotal class of phase diffusion consists of \textit{integer phase slips} $\phi \to \phi \pm 2\pi$, which reflect the periodicity of the Josephson phase. As derived from the FPE, the phase slip rate (number of events per unit time) follows the Arrhenius law at low temperatures \cite{RMP,steiner,kramers,langer,VA,DE,golubev}:
\begin{equation}\label{eq_Arr}
\gamma = \omega \exp\left( -\frac{\Delta F}{k_B T} \right).
\end{equation}
Here $\omega = \mu \sqrt{|F''(\phi_{+})|F''(\phi_{-})}/2\pi$ is the attempt frequency with the local maximum ($\phi_+$) and minimum ($\phi_-$) along the phase slip path in the washboard potential $F(\phi)$. The free energy barrier $\Delta F = F(\phi_+) - F(\phi_-)$ is path-dependent, differing for forward ($\phi\to\phi+2\pi$) and backward ($\phi\to\phi-2\pi$) slips.
In Fig. \ref{fig3}(a), these respective processes are denoted by blue and red arrows, with solid and dashed lines indicating their rate magnitudes. 

At low temperatures, thermally activated phase slips accentuate the asymmetry of the free energy landscape \( F(\phi) \), thereby amplifying the Josephson diode effect. Within the perturbative regime \(J_2\ll J_1\), the
free-energy barrier near the critical current is approximately given by
\[
\Delta F \simeq
\frac{4\sqrt{2}}{3}J_1
\left(1-\frac{|I_0|}{I_1}\right)^{3/2}
-2J_2\sin\theta\,\frac{I_0}{I_1}
\sqrt{1-\frac{I_0^2}{I_1^2}}.
\]
The barrier scaling provides a physical estimate of the thermal rounding of the current response, suggesting a characteristic current scale proportional to \(T^{2/3}\)\cite{seleznev,franz,martinis,fulton,steiner}. To quantify the resulting diode efficiency, we extract the positive and negative extrema of the steady-state supercurrent \(I_s=I_0-V/R\). 

For larger \( J_2/J_1 \), double minimal and maximal points emerge in \( F(\phi) \) within a \( 2\pi \) period, inviting the \textit{fractional phase slips} \( \phi \to \phi \pm \Delta\phi \), where \( \Delta\phi \in (0,2\pi) \) is the separation between minima within the same period. Like their integer counterparts, these fractional phase slips also enhance the diode effect at low temperatures.

In addition to activated phase slips, thermal noise produces continuous stochastic phase fluctuations, which we refer to here as \textit{phase wandering}. These \textit{phase wandering} processes act to smear out the details of the free energy landscape, including its asymmetry, and suppress the JDE. At low temperatures, this suppression leads to a reduction of the temperature scaling exponent to a value less than $2/3$.

In the high-temperature regime, where $J_{1,2}\ll k_BT$, we perform a perturbative expansion of the Fokker–Planck equation in the Josephson couplings. Retaining terms up to order $I_1^2 I_2$, we obtain
\begin{align}\label{eq_IV}
I &= \frac{1}{2}I_1^2 R\cdot \frac{V}{V_c^2 +V^2}+\frac{1}{2}I_2^2 R \cdot\frac{V}{4V_c^2 +V^2}\\\nonumber
&-\frac{3}{4}I_1^2I_2 R^2\cdot \frac{V}{V_c^2 +V^2}\cdot\frac{V}{4V_c^2 +V^2}\cdot\sin\theta,
\end{align}
where $V_c = (2eR/\hbar)k_B T$ is the characteristic thermal voltage \cite{ivanchenko}. 
The analytical result of $I$-$V$ relation, as shown in Fig. \ref{fig3}(b), is consistent with the $I$-$V$ relation derived from numerical solution to RCSJ model as shown in Fig. \ref{fig3}(c).

To leading order in the Josephson couplings, the steady
current reaches its maximum and minimum at
\(V=\pm q_0V_c\), respectively, where \(q_0>0\) satisfies
\[
I_1^2\frac{1-q_0^2}{(1+q_0^2)^2}
+I_2^2\frac{4-q_0^2}{(4+q_0^2)^2}=0.
\]
Evaluating the leading nonreciprocal correction at these
extrema yields
\[
\eta \simeq
-\frac{3I_1^2I_2R}{2V_c}
\frac{q_0\sin\theta}
{I_1^2(4+q_0^2)+I_2^2(1+q_0^2)}.
\]
For temperature-independent Josephson couplings and phase
shift, this gives \(\eta\propto 1/T\).
In the limit \(I_2\ll I_1\), \(q_0\simeq1\), whereas
\(q_0\simeq1.23159\) for \(I_1=I_2\).


The agreement between numerical and analytical findings is highlighted by the dashed guidelines and further clarified in the log–log insets of Fig. \ref{fig2}. The enhancement of diode efficiency at low temperatures, driven by phase slips, is illustrated in Fig. \ref{fig3}(a), while its suppression at high temperatures due to phase wandering is shown in Fig. \ref{fig3}(b, c). Consequently, the efficiency $\eta(T)$ reaches a maximum at an optimal temperature $T_m$, such that $|\eta(T_m)| \geq |\eta(T)|$ across the temperature range of interest in this study. We denote $\eta(T_m) \equiv \eta_m$.

\begin{figure}
\includegraphics[width=\columnwidth]{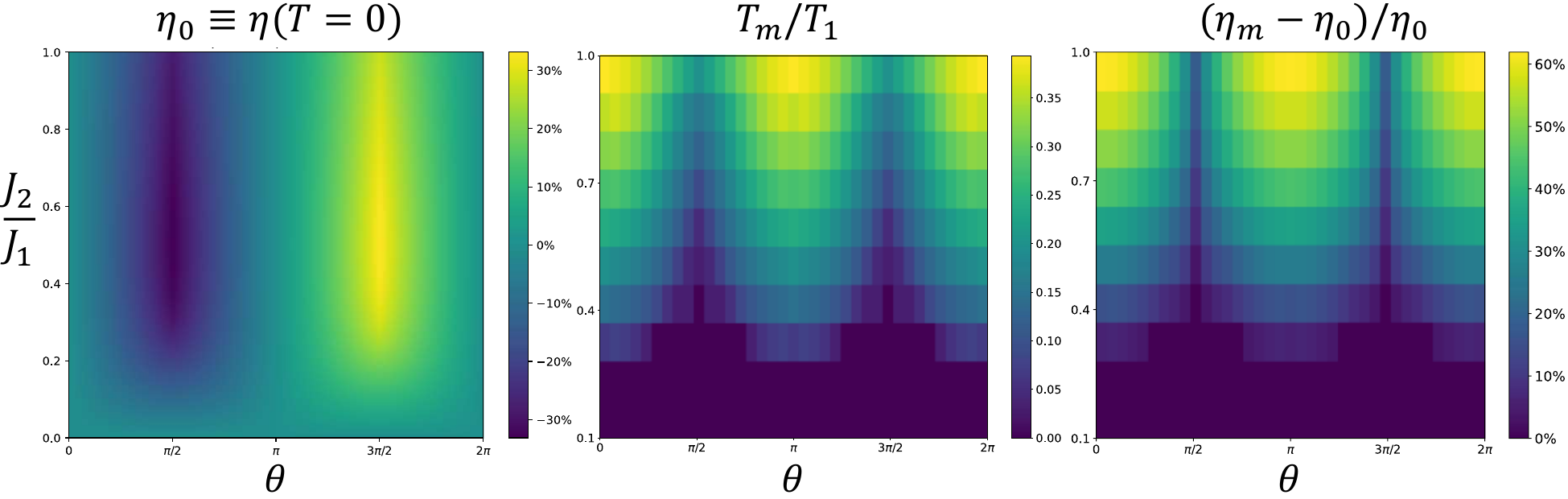}
\caption{The zero-temperature diode efficiency $\eta_0$, optimal temperature $T_m$, and efficiency enhancement $(\eta_m - \eta_0)/\eta_0$ as functions of parameters $\theta$ and $J_2/J_1$ in the minimal model.
}\label{fig4}
\end{figure}

In Fig. \ref{fig4}, we present the zero-temperature diode efficiency $\eta_0$, the optimal temperature $T_m$ (in units of $T_1 = J_1/k_B$), and the relative enhancement $(\eta_m - \eta_0)/\eta_0$ across the ($\theta$, $J_2/J_1$) parameter plane for the minimal model of Eq. (\ref{eq_UPR}). Given that our model includes only the first and second harmonics, the diode efficiency $\eta_0$ is bounded at $\pm 1/3$, with these extremes occurring at $\theta = \mp\pi/2$ and $J_2/J_1 = 1/2$. The optimal temperature $T_m$ remains bounded near $0.4T_1$, while the relative enhancement reaches up to approximately 60\%, with both $T_m$ and the enhancement maximized as $\theta \to k\pi$ and $J_2/J_1 \to 1$ for integer $k$. We anticipate that incorporating higher-order harmonics to create more asymmetric potential profiles (e.g. a sawtooth waveform) could yield significantly larger values of $|\eta_0|$, $T_m$, and $(\eta_m - \eta_0)/\eta_0$.


In the following two sections, we explore two extreme limits: the critical temperature regime where thermal fluctuations dominate and the low-temperature regime where quantum fluctuations dominate.

\textit{\textcolor{blue}{Thermal fluctuations near critical temperature}}---
As the temperature approaches the Josephson critical temperature $T_J$, the superconducting correlations in the proximitized region weaken, causing the Josephson couplings to vanish. This phase transition can be well described by a Ginzburg-Landau (GL) mean-field theory, where the free energy $F$ of the junction can be expanded in powers of the order parameters $\Delta_1$ and $\Delta_2$ from the two superconducting electrodes \cite{pal}
$F = F_0 - \gamma_1 \Delta_1^* \Delta_2 - \frac{1}{2} \gamma_2 (\Delta_1^* \Delta_2)^2 + \mathrm{c.c.} + \dots$
Here $F_0$ is the free energy in the absence of Josephson coupling, and $\gamma_1,\gamma_2\in\mathbb{C}$ denote, respectively, coupling coefficients of the single and double Cooper pair tunneling processes across the weak link.
This free energy maps to the minimal model $F-F_0=U(\phi)$ given in Eq. (\ref{eq_UPR}), with order parameters $\Delta_{1,2} = |\Delta_{1,2}| e^{i\phi_{1,2}}$, the effective phase difference $\phi = \phi_2 - \phi_1 + \arg(\gamma_1)$, the Josephson coupling energies $J_n = 2|\gamma_n| |\Delta_{1}\Delta_2|^n$ ($n=1,2$), and the crucial phase shift $\theta = \arg(\gamma_2) - 2\arg(\gamma_1)$ between two tunneling processes of Cooper pairs.
Since the pairing potentials in the proximitized region behave as $|\Delta_{1,2}| \propto \sqrt{T_J - T}$ 
~\cite{26,27,28,29}, near $T_J$ the efficiency exhibits a linear temperature dependence
$\eta =-{|\gamma_2|}/{|\gamma_1|}|\Delta_1\Delta_2| \sin \theta \propto (T_J - T)$,
vanishing completely at $T = T_J$ when superconductivity is destroyed in the proximitized region.

\textit{\textcolor{blue}{Quantum fluctuations at zero temperature}}---
At $T=0$, the RCSJ model in Eq. (\ref{eq_EE}) must be quantized \cite{Martinis, weiss}. For an isolated, unbiased JJ with no resistive shunt ($I_0=0$ and $R^{-1}=0$), energy is conserved, and the system can be quantized with the Hamiltonian
\begin{equation}\label{eq_H0}
H_0 = \frac{\hat{Q}^2}{2C} + U(\hat{\phi}), \quad [\hat{\phi}, \hat{Q}] = 2ie.
\end{equation}
Here, $\hat{\phi}$ and $\hat{Q}$ are conjugate operators representing the phase and charge of Cooper pairs, respectively, and $U(\phi)$ is given by the minimal model Eq. (\ref{eq_UPR}).


The interplay between quantum and thermal fluctuations defines a characteristic quantum temperature scale, $T_*$. Below $T_*$, quantum fluctuations dominate the phase dynamics, while above $T_*$, thermal fluctuations prevail. We can estimate $T_*$ from the energy level spacing of $H_0$, known as the plasma energy
$T_* \equiv {\sqrt{2E_C E_J}}/{k_B}$, where $E_C = (2e)^2/(2C)$ is the junction's charging energy, $E_J = \hbar I_c / (2e)$ is the Josephson energy, and $I_c$ is the mean zero-temperature critical current. For example, when $I_c \sim 1$pA, $C \sim 100 nF$ we have $T_* \sim 1.33\mu$K and $T_m\approx 5.42\mu$K using the parameters of Fig.~\ref{fig2}
and the estimate \(T_m\simeq0.4T_1\).

Therefore, the stochastic phase dynamics analysis presented in previous sections, which focuses on thermal effects, is applicable in the temperature regime $T > T_*$. 
The distinct regime of dominant quantum fluctuations ($T < T_*$) warrants a separate, fully quantum-mechanical treatment, which is beyond the scope of this work.
As demonstrated in Ref. \cite{ingold2}, the $I$-$V$ relation for a JJ described by the potential $U=-J_1\cos\phi$, can be derived from a fully quantum-mechanical treatment, which reduces to the high-temperature result given by Eq. (\ref{eq_IV}) with $J_2=0$ under the condition $e|V|\ll k_BT$.


\textit{\textcolor{blue}{Conclusion and discussion}}---
In conclusion, we have demonstrated a pronounced non-monotonic temperature dependence of the Josephson diode efficiency, which arises from the competition between the beneficial activation of asymmetric phase slips at low temperatures and the detrimental blurring of potential details by phase wandering at high temperatures. The increased thermal fluctuations degrade the phase coherence and ultimately destroy pairing correlations in the weak link, leading to the complete suppression of the Josephson diode effect.

Our specific calculations, carried out up to double Cooper pair tunneling processes, can be systematically extended to incorporate higher-order Cooper pair tunneling, as illustrated in the SM. 
We posit that our theoretical framework serves as an effective description of JDE that captures material-independent features of thermal fluctuations while neglecting system-specific microscopic details in the Josephson and GL regimes, as follows
\be\label{eq_eta_scaling}
\frac{\eta}{\eta_0}=
\begin{cases}
    1+cT^{\alpha} & T_*\ll T\ll E_J/k_B \\
    T_0/T & E_J/k_B\ll T\ll T_J \\
    a(T_J-T) & T\lesssim T_J
\end{cases}.
\ee
Our theoretical analysis shows that $c>0$ and $T_0>0$ in general, and numerical simulation suggests that $\alpha\sim 0.6$, consistent with theoretical analysis at low temperatures.

In regimes where thermal fluctuations affect both the magnitude and phase of the order parameters, the detailed behavior of JDE becomes inherently dependent on microscopic details and material-specific properties. For instance, the sign reversal of the diode efficiency, as reported in Ref. \cite{KLWang}, can be understood through the parameter $a<0$ in Eq. (\ref{eq_eta_scaling}), whose value and sign are determined by the underlying microscopic physics.

High-temperature superconductors \cite{Cu,Fe,Ni} can be considered as the electrodes of JJs to explore the temperature dependence of JDE over an extensive range.


Finally, we stress that the Gaussian noise is found to preserve the $\mathbb{Z}_2$ symmetry if it exists at $T=0$.
Whether non-Gaussian noise \cite{CL} can intrinsically break $\mathbb{Z}_2$ symmetry to stochastically generate the Josephson diode effect remains an open question for future works.

\textcolor{blue}{\textit{Acknowledgments}}---
We thank Quanxin Hu and Hong Ding for stimulating discussions and 
Zi Cai, Hua Jiang, Haiwen Liu for significant suggestions.
This work is supported by NSFC grants No.~12174021, No.~92565305, and the Cultivation Project of Shanghai Research Center for Quantum Sciences (Grant No.~LZPY2024)..

\end{document}


\title{Supplementary Material for
``Optimal Josephson diode effect due to thermal fluctuations''}

\author{Ziyang Ding}
\affiliation{Tsung-Dao Lee Institute, Shanghai Jiao Tong University, Shanghai 201210, China}
\affiliation{School of Physics and Astronomy, Shanghai Jiao Tong University, Shanghai 200240, China}
\author{Noah F. Q. Yuan}
\email{yuanfanqi@sjtu.edu.cn}
\affiliation{Tsung-Dao Lee Institute, Shanghai Jiao Tong University, Shanghai 201210, China}
\affiliation{School of Physics and Astronomy, Shanghai Jiao Tong University, Shanghai 200240, China}

\maketitle

This Supplementary Material provides the derivations and computational methods underlying the analysis of thermal effects on Josephson nonreciprocity in the main text. Our aim is to connect stochastic phase dynamics in the RSJ model to the current--voltage relation and the temperature dependence of the diode efficiency. Section I derives the overdamped Fokker--Planck equation from the Langevin dynamics through the Kramers--Moyal expansion, establishing the probabilistic framework for calculating steady-state transport. Section II derives thermally activated escape rates from the probability flux using local quadratic approximations to the potential, providing a physical basis for understanding the role of asymmetric phase slips in the low-temperature enhancement of the diode effect. Section III develops a continued-fraction solution for the two-harmonic model to calculate the steady-state supercurrent and voltage, from which the diode efficiency is extracted. Section IV extends this approach to general multi-harmonic current--phase relations through a truncated sparse Fourier-matrix formulation, enabling calculations beyond the minimal model discussed in the main text.

\section{Fokker Planck Equation}
In this section, we derive the evolution equation for the phase probability density in the overdamped limit of the stochastic RCSJ model. Starting from the Chapman--Kolmogorov equation, we obtain the Kramers--Moyal expansion and evaluate its coefficients from the Langevin equation with Gaussian white noise \cite{donati}. For the additive thermal noise considered here, the first two coefficients describe the deterministic phase drift and thermal diffusion, while all higher-order coefficients vanish, yielding the Fokker--Planck equation used in the main text. This derivation establishes how the Josephson potential, applied current, and temperature enter the probability dynamics, and provides the starting point for calculating steady-state transport with thermal noise.

\subsection{Chapman-Kolmogorov equation}
\indent For a Markov process, the corresponding Chapman-Kolmogorov equation reads: 
\begin{equation}
p\!\left(x_3, t_3 \mid x_1, t_1\right)=\int_{\Omega} \mathrm{d}x_2 \, 
p\!\left(x_3, t_3 \mid x_2, t_2\right)\,
p\!\left(x_2, t_2 \mid x_1, t_1\right),
\label{chapman}
\end{equation}
where $p(x_m,t_m \mid x_n,t_n)$ denotes the conditional probability of finding the particle at $x_m$ at time $t_m$, given that it started at $x_n$ at time $t_n$. 

\subsection{Derivation of the Kramers--Moyal Expansion}

\indent From the Chapman--Kolmogorov equation, one obtains the Kramers--Moyal expansion:
\begin{equation}
\frac{\partial}{\partial t} p\!\left(x, t \mid x_0, t_0\right)
=\sum_{m=1}^{\infty} \frac{(-1)^m}{m!} 
\frac{\partial^m}{\partial x^m}\left[D_m(x, t)\, p\!\left(x, t \mid x_0, t_0\right)\right],
\end{equation}
where the Kramers--Moyal coefficients are defined as
\begin{equation}
\begin{aligned}
D_m(x, t) &= \lim_{\Delta t \to 0} \frac{1}{\Delta t}
\int_{\Omega} \mathrm{d}x^{\prime}\,\bigl(x^{\prime}-x\bigr)^m 
p\!\left(x^{\prime}, t+\Delta t \mid x, t\right) \\
&= \lim_{\Delta t \to 0} \frac{1}{\Delta t}\,
\mathbb{E}\!\left[\bigl(x^{\prime}-x\bigr)^m \,\big|\, x, t\right]
\end{aligned}
\end{equation}
The derivation proceeds as follows.\\
Rewriting Eq.~\eqref{chapman}, we obtain
\begin{equation}
p\!\left(x, t+\Delta t \mid x_0, t_0\right)
=\int_{\Omega} \mathrm{d}x^{\prime}\, 
p\!\left(x, t+\Delta t \mid x^{\prime}, t\right)\,
p\!\left(x^{\prime}, t \mid x_0, t_0\right).
\end{equation}

Therefore, the time derivative of $p(x, t \mid x_0, t_0)$ can be expressed as
\begin{equation}
\begin{aligned}
\frac{\partial}{\partial t} p\!\left(x, t \mid x_0, t_0\right)
&= \lim_{\Delta t \to 0} \frac{1}{\Delta t} \Biggl[
\int_{\Omega} \mathrm{d}x^{\prime}\, 
p\!\left(x, t+\Delta t \mid x^{\prime}, t\right)\,
p\!\left(x^{\prime}, t \mid x_0, t_0\right) \\
&\quad -\int_{\Omega} \mathrm{d}x^{\prime}\, 
p\!\left(x^{\prime}, t+\Delta t \mid x, t\right)\,
p\!\left(x, t \mid x_0, t_0\right)\Biggr].
\label{time derivative}
\end{aligned}
\end{equation}

We now multiply both sides of Eq.\eqref{time derivative} by a smooth test function $\varphi:\Omega \to \mathbb{R}$ and integrate over $x$:
\begin{equation}
\begin{aligned}
&\frac{\partial}{\partial t} \int_{\Omega} \mathrm{d}x\, \varphi(x)\, p\!\left(x, t \mid x_0, t_0\right)\\
&= \lim_{\Delta t \to 0} \frac{1}{\Delta t}\Biggl\{
\int_{\Omega} \mathrm{d}x \int_{\Omega} \mathrm{d}x^{\prime}\,
\varphi(x)\, p\!\left(x, t+\Delta t \mid x^{\prime}, t\right)\,
p\!\left(x^{\prime}, t \mid x_0, t_0\right) \\
&\quad - \int_{\Omega} \mathrm{d}x \int_{\Omega} \mathrm{d}x^{\prime}\,
\varphi(x)\, p\!\left(x^{\prime}, t+\Delta t \mid x, t\right)\,
p\!\left(x, t \mid x_0, t_0\right)\Biggr\}.
\end{aligned}
\label{phiintegral}
\end{equation}

We now consider the Taylor expansion of the test function $\varphi$ around the point $x^{\prime}$:
\begin{equation}
\varphi(x) = \varphi(x^{\prime}) 
+ \sum_{m=1}^{\infty} \frac{(x-x^{\prime})^m}{m!}\,
\left.\frac{\partial^m \varphi}{\partial x^m}\right|_{x=x^{\prime}}.
\label{taylor}
\end{equation}

Substituting Eq.~\eqref{taylor} into Eq.~\eqref{phiintegral}, we obtain
\begin{equation}
\begin{aligned}
\frac{\partial}{\partial t} \int_{\Omega} \mathrm{d}x\, \varphi(x)\, p\!\left(x, t \mid x_0, t_0\right)
&= \int_{\Omega} \mathrm{d}x^{\prime}\, \Biggl[
\sum_{m=1}^{\infty} \frac{D_m(x^{\prime}, t)}{m!}
\left.\frac{\partial^m \varphi}{\partial x^m}\right|_{x=x^{\prime}}
\, p\!\left(x^{\prime}, t \mid x_0, t_0\right)\Biggr],
\end{aligned}
\end{equation}
where
\begin{equation}
D_m(x^{\prime}, t) = \lim_{\Delta t \to 0} \frac{1}{\Delta t}
\int_{\Omega} \mathrm{d}x\, \bigl(x-x^{\prime}\bigr)^m\,
p\!\left(x, t+\Delta t \mid x^{\prime}, t\right).
\end{equation}

Finally, by applying integration by parts, the Kramers--Moyal expansion is recovered:
\begin{equation}
\frac{\partial}{\partial t} p\!\left(x, t \mid x_0, t_0\right)
= \sum_{m=1}^{\infty} \frac{(-1)^m}{m!}\,
\frac{\partial^m}{\partial x^m}\!\left[
D_m(x, t)\, p\!\left(x, t \mid x_0, t_0\right)\right].
\end{equation}

In the special case where $D_m(x,t)=0$ for all $m \geq 3$, one obtains the Fokker--Planck equation:
\begin{equation}
\frac{\partial}{\partial t} p(x, t)
= -\frac{\partial}{\partial x}\!\left[D_1(x, t)\, p(x, t)\right]
+ \frac{1}{2}\,\frac{\partial^2}{\partial x^2}\!\left[D_2(x, t)\, p(x, t)\right],
\end{equation}
where $D_1(x,t)$ is the drift coefficient and $D_2(x,t)/2$ is the diffusion coefficient.

\subsection{From the Langevin Equation to the Kramers-Moyal Expansion}
We consider the Langevin equation:
\begin{equation}
    \dot{\phi} = -\mu\left[J_1\sin{\phi}+J_2\sin{(2\phi+\theta)}-\frac{\hbar}{2e}I_0\right]+\xi(t)
\end{equation}
where $\mu = \left(\frac{2e}{\hbar}\right)^2R$.
We can rewrite this Langevin equation as
\begin{equation}
\dot{\phi} = A(\phi, t) + B(\phi, t)\, \xi(t),
\label{langevin}
\end{equation}
where 
\begin{equation}
A(\phi,t)=-\mu\left[J_1\sin{\phi}+J_2\sin{(2\phi+\theta)}-\frac{\hbar}{2e}I_0\right], \quad B(\phi,t)=1
\end{equation}
The stochastic force \( \xi(t) \) is assumed to have the following properties:
\begin{equation}
\begin{aligned}
\langle \xi(t) \rangle &= 0, \\
\langle \xi(t_1)\, \xi(t_2) \rangle &= 2\mu k_B  T\, \delta(t_1 - t_2).
\end{aligned}
\end{equation}

Equation~\eqref{langevin} can be recast into an integral form as
\begin{equation}
\phi(t+\Delta t) - \phi = \int_t^{t+\Delta t} \mathrm{d}t_1\, A\bigl[\phi(t_1), t_1\bigr]
+ \int_t^{t+\Delta t} \mathrm{d}t_1\, B\bigl[\phi(t_1), t_1\bigr] \xi(t_1),
\end{equation}
where $\phi$ denotes the initial value $\phi(t)$. Expanding around $\phi$ gives
\begin{equation}
\begin{aligned}
\phi(t+\Delta t) - \phi = & \int_t^{t+\Delta t} \mathrm{d}t_1\, A(\phi, t_1) \\
& + \int_t^{t+\Delta t} \mathrm{d}t_1\, A^{\prime}(\phi, t_1)\, \bigl[\phi(t_1)-\phi\bigr] + \cdots \\
& + \int_t^{t+\Delta t} \mathrm{d}t_1\, B(\phi, t_1)\, \xi(t_1) \\
& + \int_t^{t+\Delta t} \mathrm{d}t_1\, B^{\prime}(\phi, t_1)\, \bigl[\phi(t_1)-\phi\bigr]\, \xi(t_1) + \cdots
\end{aligned}
\end{equation}
where primes indicate derivatives with respect to $\phi$.

By iterating this procedure, one obtains
\begin{equation}
\begin{aligned}
\phi(t+\Delta t) - \phi = {} & \int_t^{t+\Delta t} \mathrm{d}t_1\, A(\phi, t_1) \\
& + \int_t^{t+\Delta t} \mathrm{d}t_1\, A^{\prime}(\phi, t_1)\, \int_t^{t_1} \mathrm{d}t_2\, A(\phi, t_2) \\
& + \int_t^{t+\Delta t} \mathrm{d}t_1\, A^{\prime}(\phi, t_1)\, \int_t^{t_1} \mathrm{d}t_2\, B(\phi, t_2)\, \xi(t_2) + \cdots \\
& + \int_t^{t+\Delta t} \mathrm{d}t_1\, B(\phi, t_1)\, \xi(t_1) \\
& + \int_t^{t+\Delta t} \mathrm{d}t_1\, B^{\prime}(\phi, t_1)\, \xi(t_1)\, \int_t^{t_1} \mathrm{d}t_2\, A(\phi, t_2) \\
& + \int_t^{t+\Delta t} \mathrm{d}t_1\, B^{\prime}(\phi, t_1)\, \xi(t_1)\, \int_t^{t_1} \mathrm{d}t_2\, B(\phi, t_2)\, \xi(t_2) + \cdots
\end{aligned}
\end{equation}

Taking the statistical average, the first-order difference yields
\begin{equation}
\begin{aligned}
\langle \phi(t+\Delta t) - \phi \rangle = {} & \int_t^{t+\Delta t} \mathrm{d}t_1\, A(\phi, t_1) 
+ \int_t^{t+\Delta t} \mathrm{d}t_1\, A^{\prime}(\phi, t_1) \int_t^{t_1} \mathrm{d}t_2\, A(\phi, t_2) \\
& + 2D \int_t^{t+\Delta t} \mathrm{d}t_1\, B^{\prime}(\phi, t_1) \int_t^{t_1} \mathrm{d}t_2\, B(\phi, t_2)\, \delta(t_2 - t_1) + \cdots
\end{aligned}
\end{equation}
where $D = \mu k_BT$. 
From this, the first-order Kramers--Moyal coefficient is given, in the Stratonovich convention, by
\begin{equation}
D_{1}(\phi, t) = A(\phi, t) + D\, B(\phi, t)\, \frac{\partial B(\phi, t)}{\partial \phi}
\end{equation}

Similarly, the second-order Kramers--Moyal coefficient is given by
\begin{equation}
\begin{aligned}
D_{2}(\phi, t) &= \lim_{\Delta t \to 0} \frac{1}{\Delta t}
\int_t^{t+\Delta t} \mathrm{d}t_1\, B(\phi, t_1)
\int_t^{t+\Delta t} \mathrm{d}t_2\, B(\phi, t_2)\, 2D\, \delta(t_1 - t_2) \\
&= 2D\, B^2(\phi, t),
\end{aligned}
\end{equation}
while all higher-order coefficients vanish:
\begin{equation}
D_m(\phi, t) = 0, \quad \text{for } m \geq 3.
\end{equation}

Collecting these results, we summarize the Kramers--Moyal coefficients as
\begin{equation}
D_m(\phi, t) =
\begin{cases}
A(\phi, t) + D\, B(\phi, t)\, \dfrac{\partial B(\phi, t)}{\partial \phi}, & m = 1, \\[1.0em]
2D\, B^2(\phi, t), & m = 2, \\[0.5em]
0, & m \geq 3.
\end{cases}
\end{equation}

Thus, starting from the Langevin equation and applying the Kramers--Moyal expansion, one arrives at the corresponding Fokker--Planck equation \cite{rahimi}:
\begin{equation}
\frac{\partial P}{\partial t} =
- \frac{\partial}{\partial \phi} \left\{ \left[A(\phi, t) + D\, B(\phi, t)\, \frac{\partial B(\phi, t)}{\partial \phi}\right] P \right\}
+ D\, \frac{\partial^2}{\partial \phi^2} \left[B^2(\phi, t)\, P\right].
\end{equation}
For our specific model, the corresponding Fokker-Planck Equation is:
\begin{equation}
\frac{\partial P}{\partial t} = \frac{\partial}{\partial \phi} \left\{ \mu\left[J_1\sin{\phi}+J_2\sin{(2\phi+\theta)}-\frac{\hbar}{2e}I_0\right] P \right\}
+ \mu k_BT\, \frac{\partial^2}{\partial \phi^2} P
\end{equation}

\section{Kramers' Escape Rate}
In this section, we derive the thermally activated escape rates between neighboring potential minima in the high-barrier limit \cite{kramers}. Using the probability flux from the Fokker--Planck equation and quadratic approximations near the minima and barrier top, we obtain the Arrhenius law and its prefactor. Applied to the tilted Josephson potential $F(\phi)$, these rates help explain how asymmetric phase slips enhance the diode effect at low temperatures, as discussed in the main text.

\subsubsection*{Current Density}
To calculate the escape rate between two different minimal points of potential induced by thermal fluctuations, we begin with the Langevin equation for a particle moving in a potential \( U(x) \) under the influence of thermal fluctuations \( \eta(t) \). For the Josephson junction, $x$ corresponds to the phase $\phi$,
$U(x)$ denotes the tilted free energy $F(\phi)$ defined in the
main text, and $\gamma=1/\mu$ is the friction coefficient.
\[
\gamma \dot{x} = -\frac{\partial U(x)}{\partial x} + \eta(t).
\]

Rewriting this in terms of the Fokker–Planck equation, we obtain the continuity equation for the probability density \( P(x,t) \) with current density \( J \):
\[
\frac{\partial P}{\partial t} = -\frac{\partial J}{\partial x},
\]
where the current density consists of drift and diffusion terms:
\[
J = -\frac{1}{\gamma} \frac{\partial U}{\partial x} P(x,t) - D \frac{\partial P(x,t)}{\partial x},
\]
with the fluctuation–dissipation relation \( D \gamma = k_B T \).  

An equivalent representation of the current density is:
\[
J = - D e^{-\frac{U(x)}{k_B T}} \frac{\partial}{\partial x} \left( e^{\frac{U(x)}{k_B T}} P(x,t) \right).
\]

In equilibrium, where \( J = 0 \), the probability distribution takes the Boltzmann form:
\[
P(x) = P_0 \, e^{-\frac{U(x)}{k_B T}},
\]
with \( P_0 \) the normalization constant.

Assuming quasi-stationarity (\( \partial P / \partial t \approx 0 \)), the current density \( J \) becomes independent of \( x \), and we have
\[
\frac{\partial}{\partial x} \left( e^{\frac{U(x)}{k_B T}} P(x) \right) = -\frac{J}{D} e^{\frac{U(x)}{k_B T}}.
\]
\begin{figure}
\centering
\IfFileExists{potential_sm.pdf}{
\includegraphics[width=\columnwidth]{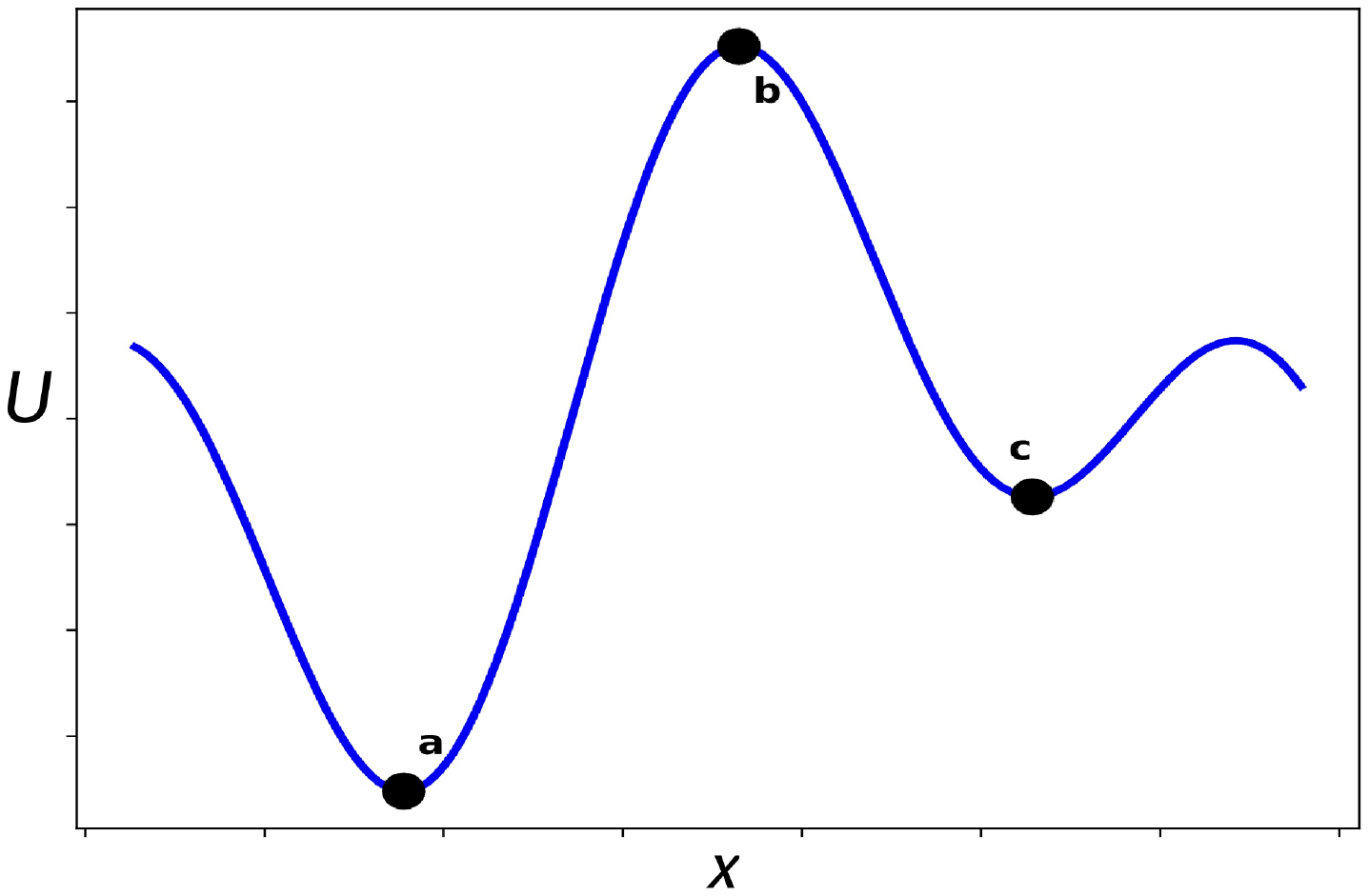}
}{
\fbox{\parbox[c][0.2\textheight][c]{0.9\columnwidth}{\centering Missing figure: \texttt{potential\_sm.pdf}}}
}
\caption{Potential $U(x)$}
\label{potential_sm}
\end{figure}
In the potential as shown in Fig \ref{potential_sm}, we integrate from \( x=a \) to \( x=c \) and get:
\[
\left. e^{\frac{U(x)}{k_B T}} P(x) \right|_a^c = -\frac{J}{D} \int_a^c e^{\frac{U(x')}{k_B T}} dx',
\]
which gives
\[
J = D \frac{ e^{\frac{U(a)}{k_B T}} P(a) - e^{\frac{U(c)}{k_B T}} P(c) }{ \int_a^c e^{\frac{U(x')}{k_B T}} dx' }.
\]

\subsubsection*{Transition Rates}

Physically, the probability current can be expressed as
\[
J = P_a r_{ac} - P_c r_{ca},
\]
where \( P_a \) and \( P_c \) are the probabilities of being localized in the wells around \( a \) and \( c \), and \( r_{ac}, r_{ca} \) are the corresponding escape rates from $a$ to $c$ or from $c$ to $a$ (assuming \( J>0 \) corresponds to flow from \( a \) to \( c \)).

\paragraph{Local Distributions.}  
Near the minimum at \( a \), when $U(b) - U(c) \gg k_B T$, $U(b) - U(a) \gg k_B T$, we have approximately the equilibrium relation:
\[
P(x) \approx P(a) \, e^{-\frac{U(x)-U(a)}{k_B T}}.
\]
Integrating over a small region \([a-\Delta,\,a+\Delta]\), and expanding the potential to quadratic order, we obtain
\[
P_a \approx P(a) \sqrt{ \frac{2\pi k_B T}{U''(a)}}.
\]
Similarly, near \( c \):
\[
P_c \approx P(c) \sqrt{ \frac{2\pi k_B T}{U''(c)}}.
\]

\paragraph{Barrier Region.}  
For the denominator integral
\[
\int_a^c e^{\frac{U(x')}{k_B T}} dx',
\]
we approximate the potential near the barrier top \( b \) as
\[
U(x) \approx U(b) - \tfrac{|U''(b)|}{2}(x-b)^2,
\]
yielding
\[
\int_a^c e^{\frac{U(x')}{k_B T}} dx' \approx e^{\frac{U(b)}{k_B T}} \sqrt{ \frac{2\pi k_B T}{|U''(b)|} }.
\]

\paragraph{Escape Rates.}  
Substituting back, the probability current can be written as
\[
J = P(a) \sqrt{ \frac{2\pi k_B T}{U''(a)} } r_{ac} \;-\; P(c) \sqrt{ \frac{2\pi k_B T}{U''(c)} } r_{ca}.
\]
Comparing with the earlier expression for \( J \), we identify the escape rates as
\[
\begin{cases} 
r_{ac} = \dfrac{\sqrt{U''(a)|U''(b)| }}{2\pi \gamma}  \; e^{-\frac{U(b)-U(a)}{k_B T}}, \\[1.2ex]
r_{ca} = \dfrac{\sqrt{U''(c)|U''(b)| }}{2\pi \gamma}  \; e^{-\frac{U(b)-U(c)}{k_B T}}. 
\end{cases}
\]

\section{Continued Fraction Method to Solve the Fokker Planck Equation}
In this section, we calculate the steady-state supercurrent and voltage of the two-harmonic Josephson model by solving the overdamped Fokker--Planck equation in Fourier space. Expanding the periodic phase probability density in Fourier moments converts the stationary equation into a recurrence relation, which we solve using a continued-fraction construction and backward recursion. Sweeping the applied bias therefore produces the transport curves and the positive and negative extrema of the steady supercurrent needed to evaluate the diode efficiency. 

Given the RSJ phase dynamics:
\begin{equation}
\dot{\phi} = -\frac{2eR}{\hbar} \left( I_1 \sin \phi + I_2 \sin(2\phi + \theta) - I_0 \right) + \xi(t)
\end{equation}
where \(\xi(t)=\frac{2e}{\hbar}V_N(t)\),
and \(V_N(t)\) denotes the Johnson--Nyquist voltage noise. The noise correlations are
\[
\langle \xi(t) \rangle = 0, \quad \langle \xi(t) \xi(t') \rangle = 2D \delta(t-t'), \quad D = \left(\frac{2e}{\hbar}\right)^2 R k_B T
\]

We can rewrite it as :
\begin{equation}
    \mathrm{d}\phi_t = \left( -\Omega \sin \phi - \Omega' \sin(2\phi + \theta) + \Omega_0 \right) \mathrm{d}t + \sqrt{2D} \, \mathrm{d}W_t
    \label{langevin_eq}
\end{equation}
where:
\[
\Omega = \frac{2eR}{\hbar} I_1, \quad \Omega' = \frac{2eR}{\hbar} I_2, \quad \Omega_0 = \frac{2eR}{\hbar}I_0.
\]

We use the probability density of the phase modulo \(2\pi\), with \(W(\phi+2\pi,t)=W(\phi,t)\) and
\(\int_0^{2\pi}W(\phi,t)\,d\phi=1\). The Fourier moments are
\begin{equation}
x_n(t)=\int_0^{2\pi}e^{in\phi}W(\phi,t)\,d\phi.
\end{equation}

Using these Fourier moments, we transform the overdamped Fokker--Planck equation derived from Eq.~\eqref{langevin_eq}, 
\begin{equation}\label{planck}
\frac{\partial W}{\partial t} = D \frac{\partial^2 W}{\partial \phi^2} + \left( \Omega \cos \phi + 2\Omega' \cos(2\phi + \theta) \right) W + \left( \Omega \sin \phi + \Omega' \sin(2\phi + \theta) - \Omega_0 \right) \frac{\partial W}{\partial \phi}
\end{equation}
into the following evolution equation for the Fourier moments:
\begin{equation}
\frac{\partial x_n}{\partial t}=\left(-D n^2+i n \Omega_0\right) x_n-\frac{\Omega n}{2}\left(x_{n+1}-x_{n-1}\right)-\frac{\Omega^{\prime} n}{2}\left(e^{i \theta} x_{n+2}-e^{-i \theta} x_{n-2}\right)
\end{equation}
In the stationary limit, we set \(\partial_t x_n=0\) and obtain the recurrence relation
\begin{equation}
2(n - i z_0) x_n = z (x_{n-1} - x_{n+1}) + z' \left( e^{-i \theta} x_{n-2} - e^{i \theta} x_{n+2} \right), \quad n \geq 1
\end{equation}
where $z_0=\frac{\Omega_0}{D}, z=\frac{\Omega}{D}, z^{\prime}=\frac{\Omega^{\prime}}{D}$
with conditions:
\begin{equation}
x_n = \text{conj}(x_{-n}), \quad x_0 = 1
\end{equation}
These dimensionless variables $z_0, z, z^{\prime}$ are defined for $T>0$; the zero-temperature response is obtained separately from the
deterministic phase dynamics.

\subsubsection*{Formulating the Second-Order Recurrence}

Similar to the continued fraction method for sinusoidal potential \cite{riskenh} as usual, to reduce the fourth-order recurrence to second-order, we assume:
\begin{equation}
x_n = A_n x_{n-1} + B_n x_{n-2}
\end{equation}

This implies:
\begin{align}
x_{n+1} &= A_{n+1} x_n + B_{n+1} x_{n-1} \\
x_{n+2} &= A_{n+2} x_{n+1} + B_{n+2} x_n
\end{align}

\subsubsection*{Substituting into the Original Recurrence}

Substituting these into the original recurrence:
\begin{align}
2(n - i z_0) x_n &= z (x_{n-1} - (A_{n+1} x_n + B_{n+1} x_{n-1})) \notag \\
&\quad + z' \left( e^{-i \theta} x_{n-2} - e^{i \theta} (A_{n+2} x_{n+1} + B_{n+2} x_n) \right)
\end{align}

Expanding and collecting terms:
\begin{align}
2(n - i z_0) x_n &= z (1 - B_{n+1}) x_{n-1} - z A_{n+1} x_n \notag \\
&\quad + z' e^{-i \theta} x_{n-2} - z' e^{i \theta} A_{n+2} x_{n+1} - z' e^{i \theta} B_{n+2} x_n
\end{align}

Substitute $x_{n+1}$ again:
\begin{align}
2(n - i z_0) x_n &= z (1 - B_{n+1}) x_{n-1} - z A_{n+1} x_n \notag \\
&\quad + z' e^{-i \theta} x_{n-2} - z' e^{i \theta} A_{n+2} (A_{n+1} x_n + B_{n+1} x_{n-1}) \notag \\
&\quad - z' e^{i \theta} B_{n+2} x_n
\end{align}

\subsubsection*{Coefficient Matching}

Comparing with $x_n = A_n x_{n-1} + B_n x_{n-2}$:
\begin{align}
A_n &= \frac{z (1 - B_{n+1}) - z' e^{i \theta} A_{n+2} B_{n+1}}{2(n - i z_0) + z A_{n+1} + z' e^{i \theta} (A_{n+2} A_{n+1} + B_{n+2})} \\
B_n &= \frac{z' e^{-i \theta}}{2(n - i z_0) + z A_{n+1} + z' e^{i \theta} (A_{n+2} A_{n+1} + B_{n+2})}
\end{align}

\subsubsection*{Backward Recursion}

Initialize for large $N$:
\begin{align}
A_{N-1}, A_N &= 0 \\
B_{N-1}, B_N&= 0
\end{align}
Here the cutoff $N$ should be increased until the resulting current and voltage converge.
For $n = N-2$:
\begin{align}
A_{N-2} &= \frac{z}{2(N-2 - i z_0)} \\
B_{N-2} &= \frac{z' e^{-i \theta}}{2(N-2 - i z_0)}
\end{align}

For $n = N-3$ to $n = 1$:
\begin{align}
A_n &= \frac{z (1 - B_{n+1}) - z' e^{i \theta} A_{n+2} B_{n+1}}{D_n} \\
B_n &= \frac{z' e^{-i \theta}}{D_n}
\end{align}
where
\begin{equation}
D_n = 2(n - i z_0) + z A_{n+1} + z' e^{i \theta} (A_{n+2} A_{n+1} + B_{n+2})
\end{equation}

\subsubsection*{Solving for $x_1$ and $x_2$}

Using the boundary condition $x_0 = 1$ and symmetry:
\begin{equation}
x_1 = A_1 x_0 + B_1 x_{-1} = A_1 + B_1 \text{conj}(x_1)
\end{equation}

This equation can be solved by fixed-point iteration, which converges provided that \(|B_1|<1\):
\begin{equation}
x_1^{(k+1)} = A_1 + B_1 \text{conj}(x_1^{(k)})
\end{equation}

Then compute:
\begin{equation}
x_2 = A_2 x_1 + B_2 x_0 = A_2 x_1 + B_2
\end{equation}

\subsubsection*{Computing $i$ and $v$}

Finally, the normalized current and voltage are:

\begin{align}
i &= z\operatorname{Im}(x_1)
   +z'\operatorname{Im}(e^{i\theta}x_2),\\
v &= z_0-i.
\end{align}
Here the dimensionless current and voltage are defined as
\[
i=\frac{\hbar\langle I_J\rangle}{2e k_BT},
\qquad
v=\frac{\hbar\langle V\rangle}{2eR k_BT}.
\]

\section{General Multi-Harmonic Current-Phase Relations}

In this section, we extend the steady-state transport calculation to a current-phase relation containing an arbitrary finite number of harmonics. We first derive the corresponding Fourier-moment equations and then truncate the stationary system at a finite mode cutoff. The normalization condition gives $x_0=1$, and the remaining Fourier moments are calculated by solving the truncated stationary equations as a sparse linear system. This formulation provides a practical extension of the two-harmonic calculation without requiring increasingly complicated recursions. It implements the generalization discussed in the main text and provides a means to investigate how additional harmonics modify the thermal dependence of Josephson nonreciprocity.

\subsection{Problem Setup and Common Fourier Equation}

Consider the multi-harmonic current-phase relation
\begin{equation}
    I(\phi)=\sum_{k=1}^{M} I_k \sin(k\phi+\theta_k).
\end{equation}
The overdamped phase dynamics is
\begin{equation}
    \mathrm{d} \phi_t
    =
    \left[
        -\sum_{k=1}^{M}\Omega_k \sin(k\phi+\theta_k)
        +\Omega_0
    \right]\mathrm{d} t
    +\sqrt{2D}\,\mathrm{d} W_t,
\end{equation}
with
\begin{equation}
    \Omega_k=\frac{2eRI_k}{\hbar},
    \qquad
    \Omega_0=\frac{2eI_0R}{\hbar}.
\end{equation}
The associated Fokker--Planck equation for the phase density \(W(\phi,t)\) is
\begin{equation}
    \frac{\partial W}{\partial t}
    =
    -\frac{\partial}{\partial \phi}\!\left[
        \left(
            -\sum_{k=1}^{M}\Omega_k \sin(k\phi+\theta_k)+\Omega_0
        \right)W
    \right]
    +
    D\frac{\partial^2 W}{\partial \phi^2}.
\end{equation}
Expanding the drift derivative gives
\begin{equation}
    \frac{\partial W}{\partial t}
    =
    D\frac{\partial^2 W}{\partial \phi^2}
    +
    \sum_{k=1}^{M}
    \left[
        k\Omega_k \cos(k\phi+\theta_k)W
        +
        \Omega_k \sin(k\phi+\theta_k)\frac{\partial W}{\partial \phi}
    \right]
    -
    \Omega_0 \frac{\partial W}{\partial \phi}.
\end{equation}

Define Fourier moments
\begin{equation}
    x_n(t)=\int_0^{2\pi} e^{i n\phi}W(\phi,t)\,\mathrm{d}\phi.
\end{equation}
All phase integrals below are taken over $[0,2\pi)$, with periodic boundary conditions.

Because \(W\) is real and normalized,
\begin{equation}
    x_{-n}=x_n^*,
    \qquad
    x_0=1.
\end{equation}

The transforms of the time derivative, diffusion term, and bias term are
\begin{align}
    \int e^{i n\phi}\frac{\partial W}{\partial t}\,\mathrm{d}\phi
    &=\frac{\partial x_n}{\partial t},\\
    D\int e^{i n\phi}\frac{\partial^2 W}{\partial \phi^2}\,\mathrm{d}\phi
    &=-Dn^2 x_n,\\
    -\Omega_0\int e^{i n\phi}\frac{\partial W}{\partial \phi}\,\mathrm{d}\phi
    &=i n\Omega_0 x_n.
\end{align}

Now fix one harmonic \(k\). Using
\begin{align}
    \cos(k\phi+\theta_k)
    &=\frac{1}{2}\left(e^{i(k\phi+\theta_k)}+e^{-i(k\phi+\theta_k)}\right),\\
    \sin(k\phi+\theta_k)
    &=\frac{1}{2i}\left(e^{i(k\phi+\theta_k)}-e^{-i(k\phi+\theta_k)}\right),
\end{align}
the cosine term contributes
\begin{equation}
    \int e^{i n\phi}k\Omega_k \cos(k\phi+\theta_k)W\,\mathrm{d}\phi
    =
    \frac{k\Omega_k}{2}
    \left(
        e^{i\theta_k}x_{n+k}
        +
        e^{-i\theta_k}x_{n-k}
    \right).
\end{equation}
For the derivative term, integrate by parts:
\begin{align}
    &\Omega_k\int e^{i n\phi}\sin(k\phi+\theta_k)\frac{\partial W}{\partial \phi}\,\mathrm{d}\phi
    \\
    &=
    -\Omega_k \int
    \frac{\partial}{\partial \phi}
    \left[
        e^{i n\phi}\sin(k\phi+\theta_k)
    \right]W\,\mathrm{d}\phi \\
    &=
    -\frac{\Omega_k}{2}
    \left[
        (n+k)e^{i\theta_k}x_{n+k}
        -
        (n-k)e^{-i\theta_k}x_{n-k}
    \right].
\end{align}
Adding the two parts yields the compact contribution
\begin{equation}
    \frac{n\Omega_k}{2}
    \left(
        e^{-i\theta_k}x_{n-k}
        -
        e^{i\theta_k}x_{n+k}
    \right).
\end{equation}

Therefore the full Fourier equation is
\begin{equation}
    \frac{\partial x_n}{\partial t}
    =
    \left(-Dn^2+i n\Omega_0\right)x_n
    +
    \sum_{k=1}^{M}
    \frac{n\Omega_k}{2}
    \left(
        e^{-i\theta_k}x_{n-k}
        -
        e^{i\theta_k}x_{n+k}
    \right).
\end{equation}
In the stationary limit \(\partial_t x_n=0\), define
\begin{equation}
    z_0=\frac{\Omega_0}{D},
    \qquad
    z_k=\frac{\Omega_k}{D},
\end{equation}
and divide by \(Dn/2\) for \(n\neq 0\). The stationary Fourier recurrence becomes
\begin{equation}
    \boxed{
    2(n-i z_0)x_n
    =
    \sum_{k=1}^{M}
    z_k
    \left(
        e^{-i\theta_k}x_{n-k}
        -
        e^{i\theta_k}x_{n+k}
    \right),
    \qquad n\neq 0.
    }
\end{equation}
The direct matrix method described below solves this stationary Fourier system after truncation.

\subsection{Direct Sparse-Matrix Solution for General \(M\)}

\subsubsection{Why the direct matrix formulation is natural}

For general \(M\), the stationary equation
\begin{equation}
    2(n-i z_0)x_n
    =
    \sum_{k=1}^{M}
    z_k
    \left(
        e^{-i\theta_k}x_{n-k}
        -
        e^{i\theta_k}x_{n+k}
    \right)
\end{equation}
is an infinite \(M\)-step recurrence. One could still convert it into a
higher-order continued fraction or a block transfer recursion, but the algebra
and closure become progressively more cumbersome as \(M\) increases. We can solve the truncated linear
system directly. 

\subsubsection{Truncated mode set}

Fix a cutoff \(N\) and keep all nonzero modes
\begin{equation}
    \mathcal{S}_N=\{-N,-N+1,\dots,-1,1,2,\dots,N\}.
\end{equation}
We choose $N\geq M$ and close the truncated system by setting $x_n=0$ for $|n|>N$. The cutoff should be increased until the calculated supercurrent, voltage, and diode efficiency converge. 
Define the unknown vector
\begin{equation}
    \bm{u}
    =
    \begin{pmatrix}
        x_{-N} & x_{-N+1} & \cdots & x_{-1} & x_1 & \cdots & x_N
    \end{pmatrix}^{\mathsf T}.
\end{equation}
This contains \(2N\) complex unknowns. The mode \(x_0=1\) is not treated as an
unknown; it is absorbed into the right-hand side.

\subsubsection{Matrix assembly}

Move all unknown-mode contributions to the left:
\begin{equation}
    2(n-i z_0)x_n
    -
    \sum_{k=1}^{M} z_k e^{-i\theta_k}x_{n-k}
    +
    \sum_{k=1}^{M} z_k e^{i\theta_k}x_{n+k}
    =0.
\end{equation}
For each row indexed by \(n\in \mathcal{S}_N\), define
\begin{align}
    A_{n,n}&=2(n-i z_0),\\
    A_{n,n-k}&=-z_k e^{-i\theta_k}
    \qquad \text{if } n-k\in \mathcal{S}_N,\\
    A_{n,n+k}&=+z_k e^{i\theta_k}
    \qquad \text{if } n+k\in \mathcal{S}_N.
\end{align}
Whenever \(n-k=0\), the term \(-z_k e^{-i\theta_k}x_0\) is moved to the
right-hand side, contributing
\begin{equation}
    b_n \leftarrow b_n + z_k e^{-i\theta_k}.
\end{equation}
Whenever \(n+k=0\), the term \(+z_k e^{i\theta_k}x_0\) is moved to the
right-hand side, contributing
\begin{equation}
    b_n \leftarrow b_n - z_k e^{i\theta_k}.
\end{equation}
Thus the truncated system is
\begin{equation}
    \boxed{
    \bm{A}\bm{u}=\bm{b}.
    }
\end{equation}

\subsubsection{Sparsity structure}

Each row couples \(x_n\) only to the modes \(x_{n\pm1},x_{n\pm2},\dots,x_{n\pm M}\).
Therefore each row has at most
\begin{equation}
    1+2M
\end{equation}
nonzero coefficients, apart from the known-mode contributions already moved into
\(\bm{b}\). In that sense the matrix is banded up to the omission of the zero mode
from the indexing. For moderate cutoffs the matrix is sparse and structured, so a
sparse direct solver is efficient and robust.

\subsubsection{Current reconstruction}

Once the truncated modes are solved, the dimensionless supercurrent is
\begin{equation}
    \boxed{
    i_s
    =
    \sum_{k=1}^{M}
    z_k\,\operatorname{Im}\!\left(e^{i\theta_k}x_k\right).
    }
\end{equation}
The dimensionless voltage is
\begin{equation}
    v=z_0-i_s.
\end{equation}
Sweeping \(z_0\) then gives the \(I\)-\(V\) curve and
\begin{equation}
    \eta(T)=\frac{i_{\max}+i_{\min}}{i_{\max}-i_{\min}}.
\end{equation}
Here $i_{\max}$ and $i_{\min}$ are the maximum and minimum of the steady-state supercurrent at fixed temperature. They correspond to the positive critical
current and minus the negative critical-current magnitude,
respectively, in the main text.